\documentclass[aps,prd,reprint,superscriptaddress,nofootinbib,msmath,amssymb]{revtex4-2}
\usepackage{amsmath,amssymb}
\usepackage{graphicx}
\usepackage{booktabs}
\usepackage{siunitx}
\usepackage{xcolor}
\usepackage[colorlinks=true,linkcolor=blue,citecolor=blue,urlcolor=blue]{hyperref}

\graphicspath{{./}{figures/}{figs/}}
\newcommand{\Enu}{E_\nu}
\newcommand{\kwin}{k_\mathrm{win}}
\newcommand{\ktot}{k_\mathrm{tot}}
\newcommand{\Kwin}{K_\mathrm{win}}
\newcommand{\Ktot}{K_\mathrm{tot}}
\newcommand{\muwin}{\mu_\mathrm{win}}
\newcommand{\mutot}{\mu_\mathrm{tot}}
\newcommand{\fwin}{f_\mathrm{win}}
\newcommand{\Ponly}{P_\mathrm{only}}
\newcommand{\Pmax}{P_\mathrm{only}^\mathrm{max}}

\newcommand{\Tthr}{T_\mathrm{thr}}
\newcommand{\Tmax}{T_\mathrm{max}}

\newcommand{\Epiv}{E_\mathrm{pivot}}

\newcommand{\Rlo}{R_\mathrm{lo}}
\newcommand{\Rhi}{R_\mathrm{hi}}

\begin{document}

\title{Could the LZ event be from an astrophysical transient?}
\author{Kate Scholberg}
\affiliation{Department of Physics, Duke University, Durham, NC 27708 USA}
\date{\today}

\begin{abstract}
The LZ experiment has recently reported a single 248~keVr recoil
event, which has already generated many hypotheses for its origin.
The event's consistency with standard dark-matter weakly interacting
massive particle (WIMP) scenarios is poor.  If the event had been
generated by a coherent elastic neutrino-nucleus scatter,
incident neutrino energies of a few hundred MeV would be required.
The required flux would furthermore be well above the so-called
``neutrino fog'' level, which suggests that an atmospheric neutrino
background is not the origin.  However, the neutrino fog assumes a
steady-state source.  Here we investigate the possibility that the
event is due to a transient spike of neutrinos incident in some time
window (leaving aside that there is no obvious standard source of
few-hundred-MeV neutrinos).  The conclusion is that an interpretation
of the LZ event as being associated with a transient source of neutrinos subject to standard-model weak interactions
is strongly disfavored.
Nevertheless an exotic transient source cannot be excluded and
coincidence searches with large detectors could potentially rule out
such scenarios.
\end{abstract}

\maketitle

% =========================================================================
\section{Introduction}
\label{sec:intro}

The LUX-ZEPLIN (LZ) liquid-xenon dark-matter search collaboration~\cite{LZ:2020} has
recently reported a single 248~keVr nuclear recoil
event~\cite{LZ:2026axp}.  The event is well separated from electronic
backgrounds and seems to be a lone anomalous event.  If interpreted as
a standard WIMP recoil, it would correspond to masses in the few hundred GeV/c$^2$
range and spin-independent couplings in the few times 10$^{-44}$~cm$^2$ range in the usual WIMP
parameter space; however, these parameters are already excluded by about three orders of magnitude.  Standard WIMP-scatter kinematics are such that a single scatter without accompanying lower-energy recoils in this kind of model is unlikely.   Numerous other interpretations have been
put
forward, e.g.,~\cite{DiMauro:2026ldr,Chattaraj:2026hui,Mahapatra:2026glu,Fan:2026kxx,Freese:2026sga,Smirnov:2026aqk,Su:2026rwz,Baer:2026fpy,Kannike:2026qyl,Unwin:2026rdp,Aghaie:2026vsu,OHare:2026nqi,Jeesun:2026vzo}.  Boosted and inelastic varieties of dark matter are popular explanations.

The ``neutrino floor'' or, in the recently favored terminology, the
``neutrino fog''~\cite{Billard:2013qya,OHare:2021utq} corresponds to the
region of WIMP parameter space for which coherent elastic neutrino-nucleus scattering (CEvNS)~\cite{Freedman:1974,Drukier:1984} interactions
can fake WIMP recoils.  In the region of parameter space consistent
with the LZ event, the fog's origin is due to atmospheric neutrinos with energies higher than $\sim$100~MeV.
Neutrinos of several hundred MeV are capable of producing $\sim$200 keVr
recoils.  In the relevant region, the fog is some orders of
magnitude below the best WIMP limits~\cite{OHare:2020lva}, indicating that atmospheric neutrinos are an unlikely explanation.

However, the atmospheric flux is steady-state.  This brief note asks
the question: what if the LZ event came from an astrophysical
\textit{transient}, i.e., the incident recoil-inducing flux increased
markedly in some time window around the time of the recording of this
event?  Although the physical origin of such a flux is not obvious (Ref.~\cite{Chattaraj:2026hui} explores some exotic possibilities), we
nevertheless investigate the possibility for a transient of several
hundred MeV neutrinos to create a recoil via CEvNS.

% =========================================================================
\section{CEvNS in xenon}
\label{sec:cevns}

CEvNS is a standard model (SM) neutral-current (NC) weak process, the
coherent scattering of a neutrino with an entire nucleus.  CEvNS was
first measured by the COHERENT experiment in 2017~\cite{COHERENT:2017}
using tens-of-MeV-scale stopped-pion neutrinos; COHERENT has
subsequently measured CEvNS on argon~\cite{COHERENT:2020iec} and
germanium~\cite{COHERENT:2026yje}, demonstrating consistency with the
SM-predicted $N^2$ dependence of the cross section, where $N$ is the
number of neutrons in the nucleus.  CEvNS has also been
measured by CONUS+~\cite{Ackermann:2025obx}, a reactor-neutrino experiment in the several-MeV regime.
CEvNS from solar neutrinos, making up the neutrino fog in the $\sim$1--10 GeV/c$^2$ range of
WIMP mass parameter space, has now been measured by three LXe dark
matter experiments, PandaX-4T~\cite{PandaX:2024muv},
XENONnT~\cite{XENON:2024ijk} and LZ~\cite{LZ:2025igz}.

\subsection{CEvNS cross section}
\label{sec:cevns-xs}

Assuming vector coupling only, the CEvNS differential cross section in the SM is

\begin{equation}
  \begin{split}
  \frac{d\sigma}{dT}(\Enu,T)
  &= \frac{G_F^2 M}{4\pi}\,Q_{W}^2\,\mathcal{F}^2(q)
    \left[1-\frac{M T}{2\Enu^2}-\frac{T}{\Enu}\right],\\
  &\qquad 0\le T\le \Tmax ,
  \end{split}
  \label{eq:dsigdT}
\end{equation}

where
\begin{equation}
  Q_{W} = N - \left(1-4\sin^2\theta_W\right) Z ,
  \label{eq:QW}
\end{equation}

and the momentum transfer is
\begin{equation}
  q = \sqrt{2MT+T^2}.
  \label{eq:q}
\end{equation}

Here, $M$ is the mass of the nucleus, $N$ is the neutron number, $Z$ is the proton number, $E_\nu$ is the neutrino energy, $T$ is the recoil energy.  Weak-interaction parameters can be found in Appendix~\ref{app:cevns}.
The maximum recoil energy is given by,

\begin{equation}
  \begin{gathered}
  \Tmax(\Enu) = \frac{2\Enu^2}{M+2\Enu},\\
  E_{\nu,\mathrm{min}}(T) = \frac{1}{2}\left(T+\sqrt{T^2+2MT}\right).
  \end{gathered}
  \label{eq:kinematics}
\end{equation}

For natural xenon isotopes, the minimum neutrino energy required for the observed $T_0=248$~keVr ranges from 120 to 125~MeV. 

The choice of nuclear form factor, which is often approximated as unity at lower momentum transfer (such as for solar and reactor neutrinos), does matter in this regime.  The form factor $\mathcal{F}(q)$ is the Fourier transform of the nucleon spatial distribution; here we use two commonly used form factors, Helm~\cite{Helm:1956,Lewin:1996} and Klein--Nystrand~\cite{Klein:1999} with standard parameters. See Appendix~\ref{app:cevns} for more details. Neutrinos and antineutrinos are treated identically.

We assume  natural xenon abundances and 4.7 tonnes of xenon to compute CEvNS event rates in LZ, using the number of target nuclei of isotope $i$,

\begin{equation}
  n_i = f_i\,\frac{M_\mathrm{det}\,N_A}{m_\mathrm{Xe}},
  \label{eq:ni}
\end{equation}
where $M_\mathrm{det}$ is the xenon mass, $N_A$ is Avogadro's number, $f_i$ is the isotopic fraction, and $m_\mathrm{Xe}$ is the average molar mass of xenon.  We then have, for incident neutrino fluence $F$, counts differential in $T$ according to a sum over isotopes,

\begin{equation}
  \frac{dN}{dT}(T;\Enu,F) = F\,\epsilon(T)\sum_i n_i\,\frac{d\sigma_i}{dT}(\Enu,T),
  \label{eq:dNdT}
\end{equation}

where $\frac{d\sigma_i}{dT}(\Enu,T)$ is for isotope $i$, and $\epsilon(T)$ is the detection efficiency as a function of true recoil energy $T$.
We also assume a recoil energy window around $T_0$ of 225--271~keVr, corresponding to approximately the energy resolution of the detector at that energy (consistent with the treatment of Ref.~\cite{Chattaraj:2026fxn}). 
%
% =========================================================================
\section{Monochromatic fluences}
\label{sec:ponly}

We deal with neutrino fluences here, i.e., fluxes integrated over time.  Any time window of interest can then be used for determining event counts.

To find the probability for a given fluence $F$ of a single event in the observed energy window, we compute a sum over isotopic contributions for the expected counts per fluence in the window and in total:

\begin{equation}
  \begin{gathered}
  \kwin(\Enu) = \sum_i n_i\int dT\,\frac{d\sigma_i}{dT}\,\epsilon(T)\,p_\mathrm{win}(T),\\
  \ktot(\Enu) = \sum_i n_i\int_{\Tthr}^{\Tmax}\frac{d\sigma_i}{dT}\,\epsilon(T)\,dT.
  \end{gathered}
  \label{eq:k}
\end{equation}

We also apply the detector responses from the supplemental material, Fig.~S2 of Ref.~\cite{LZ:2026axp}, and assume a Gaussian energy resolution.  The lower integration threshold is $\Tthr=1$~keVr.  See Appendix~\ref{app:lz} for details of $\epsilon(T)$ and $p_\mathrm{win}(T)$.

The mean expected counts in the window and the total are, respectively, 

\begin{equation}
  \muwin = F\kwin,
  \qquad
  \mutot = F\ktot.
  \label{eq:mu}
\end{equation}

The probability of the single observed event is then,

\begin{equation}
  \Ponly = \muwin\,e^{-\mutot} = F\kwin\,e^{-F\ktot}.
  \label{eq:Ponly}
\end{equation}

The fluence that maximizes this probability is then

\begin{equation}
  \begin{gathered}
  \frac{\partial\Ponly}{\partial F}=0
  \;\Rightarrow\;
  F^\ast = \frac{1}{\ktot},\\
  \Pmax = \Ponly(F^\ast) = \frac{\fwin}{e},
  \qquad
  \fwin = \frac{\kwin}{\ktot}.
  \end{gathered}
  \label{eq:Fstar}
\end{equation}

\begin{figure*}[htbp]
  \centering
  \includegraphics[width=\textwidth]{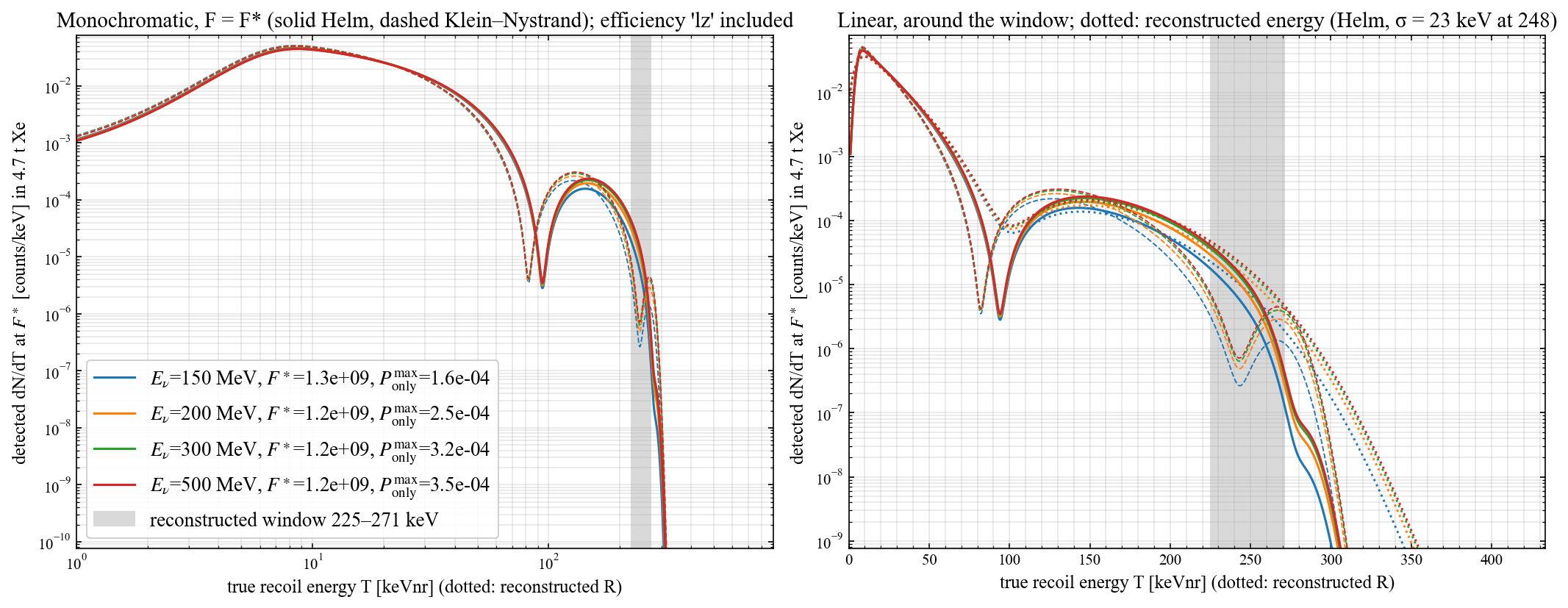}
  \caption{CEvNS recoil spectrum in natural xenon for several assumed monochromatic fluences, folded with the LZ detection efficiency from Ref.~\cite{LZ:2026axp} supplemental material.  Each fluence used is the maximum-probability $F^*$ for the given energy.  The vertical gray bar represents the event energy reconstruction window.  The right plot uses a linear recoil energy scale.  Solid lines are for the Helm form factor and dashed lines are for the Klein--Nystrand form factor.}
  % dN/dT at F* for E_nu = 150, 200, 300, 500 MeV; log and linear T; window shaded.
  \label{fig:spectra-mono}
\end{figure*}

Figure~\ref{fig:spectra-mono} shows the expected CEvNS recoil energy spectra for a few example neutrino energies over threshold for producing a 248~keVr recoil, showing also the LZ event observation slice. 

\begin{figure}[htbp]
  \centering
  \includegraphics[width=\columnwidth]{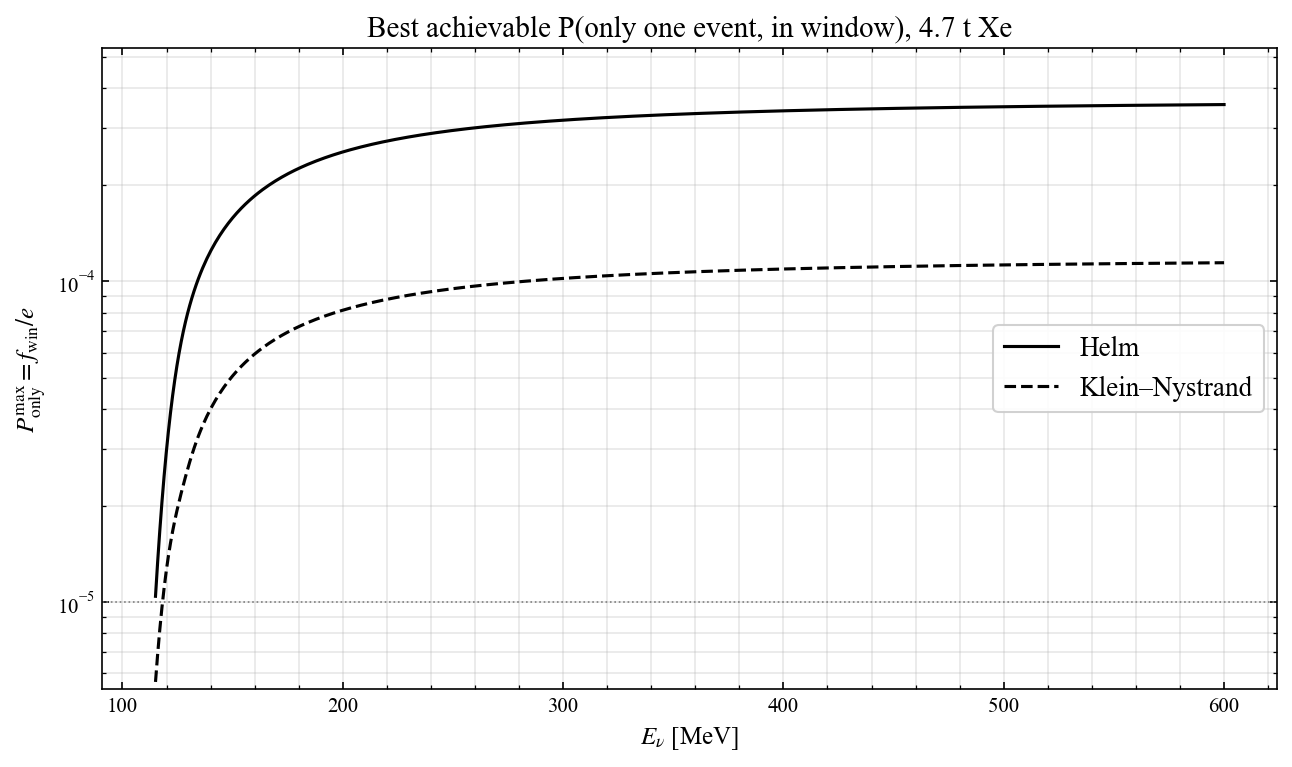}
  \caption{Maximum probability of observing the single LZ event, given a monochromatic fluence of a given energy.  The solid line corresponds to a Helm form factor assumption and the dashed line corresponds to a Klein--Nystrand assumption.}
  % Left: F* = 1/k_tot and P_only = P_MIN band edges vs E_nu (solid Helm, dashed KN).
  % Right: P_only^max = f_win/e vs E_nu.
  \label{fig:fstar-pmax}
\end{figure}

Figure~\ref{fig:fstar-pmax} shows the maximum probability corresponding to $F^*$ as a function of monochromatic neutrino energy.  These are small probabilities, reflecting that for a given fluence, one tends to expect many more softer than harder recoils, and the observed recoil window represents only a small slice of the expected recoil energy probability density distribution.  For the Klein--Nystrand form-factor assumption, also shown, one can see from Fig.~\ref{fig:spectra-mono} that probabilities are smaller because the LZ event recoil energy happens to be close to a form-factor node.   These probabilities should be compared to LZ's approximate probability for a single background event of 10$^{-2}$, corresponding to an expectation of 0.01 events~\cite{LZ:2026axp}.  One can conclude that the hypothesis that the LZ event is a CEvNS event is strongly disfavored, especially given that the CEvNS hard-scatter probabilities are maximized over fluence. (We note that the requirement of exactly one event could be loosened slightly by considering the set of low-energy recoils existing in the LZ data set; nevertheless we still expect a similar conclusion.)    Refs.~\cite{Chattaraj:2026fxn,Brdar:2026ukx} have pointed out these issues for an elastic scattering hypothesis.

\begin{figure}[htbp]
  \centering
  \includegraphics[width=\columnwidth]{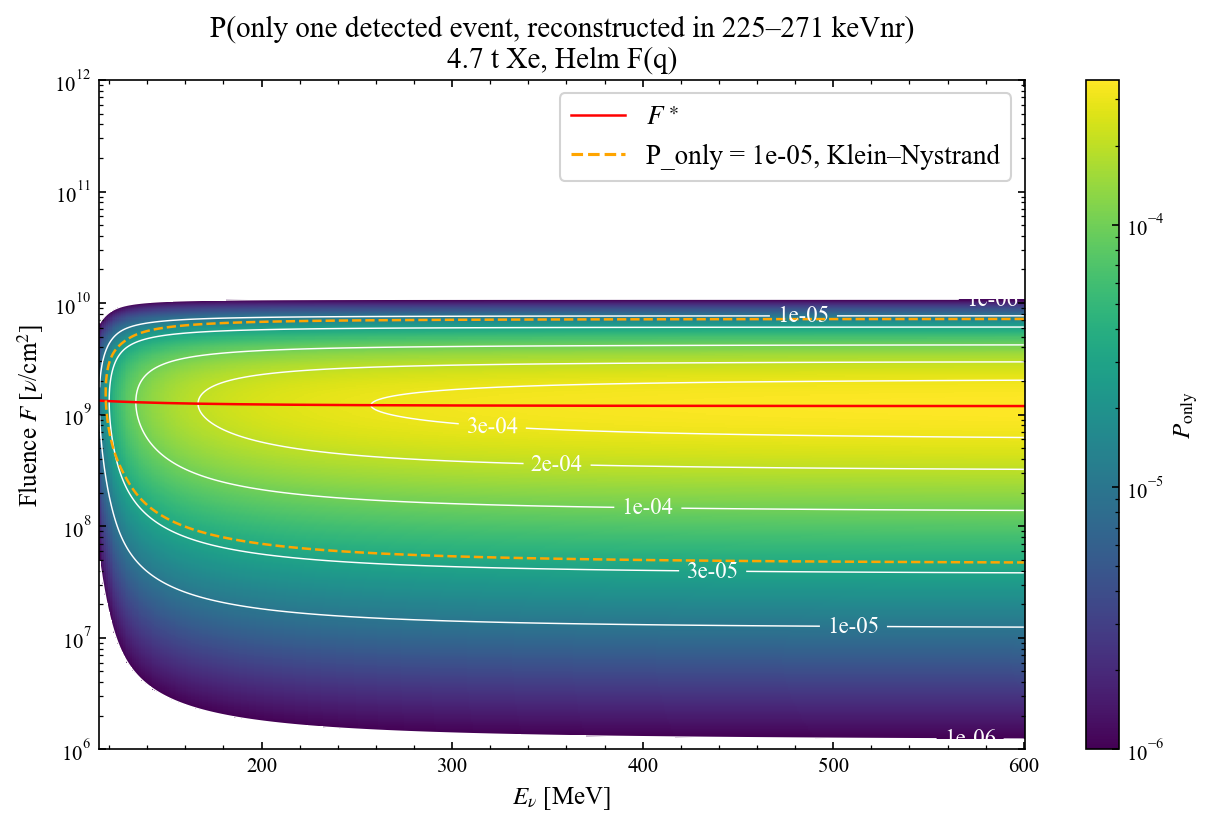}
  \caption{Probability of observing the LZ event as a CEvNS recoil as a function of fluence and energy, for monochromatic fluence assumption and Helm form factor. The dashed line corresponds to the Klein--Nystrand assumption for $\Ponly=10^{-5}$.  The white contours are iso-probability lines.}
  % P_only map in (E_nu, F), Helm; contours 1e-6 ... 8e-5; red F*; orange dashed KN P_only = P_MIN.
  \label{fig:ponly-map}
\end{figure}

Figure~\ref{fig:ponly-map} shows probability of the single LZ event as a function of fluence and energy, for monochromatic fluences.\footnote{Note that the probability saturates at about $3.5\times 10^{-4}$ for neutrino energies above about 400~MeV; however, the conclusions of this paper regarding coincident rates of inelastics only strengthen at higher neutrino energy because these event rates increase.}
%Uncties on FF

% =========================================================================
\subsection{Water Cherenkov comparison}
\label{sec:water}

Although the probabilities that the LZ event comes from a neutrino source are small, due to the absence of soft recoils accompanying a hard one, we nevertheless take this one step further.  Assuming the LZ recoil comes from an astrophysical neutrino transient, we ask what kinds of corresponding signals would be observed in large neutrino detectors. We take Super-K's 22.5~kton fiducial water volume~\cite{SK:2003} as the example.  A liquid-scintillator-based detector such as SNO+~\cite{SNO:2021xpa} or KamLAND-Zen~\cite{KamLAND-Zen:2024eml} would also be relevant; in fact, low threshold and lack of Cherenkov threshold would enable sensitivity to elastic scatters on protons and CEvNS on carbon. (JUNO~\cite{JUNO:2021vlw} was not running at the time of the LZ event's occurrence.)

\begin{figure}[htbp]
  \centering
  \includegraphics[width=\columnwidth]{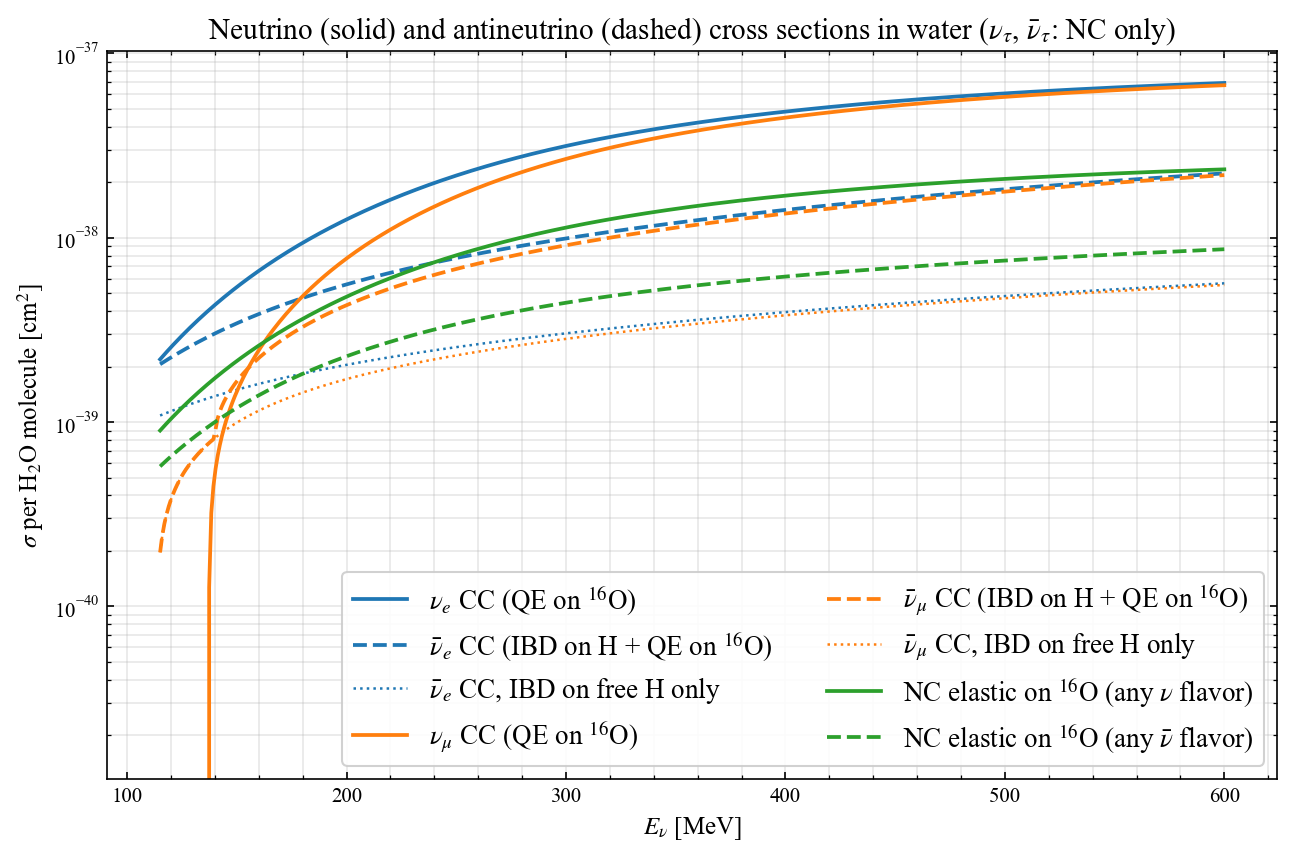}
  \caption{Neutrino and antineutrino interaction cross sections of relevance for water Cherenkov detectors in the few-hundred-MeV regime~\cite{LlewellynSmith:1972,Ahrens:1987,Smith:1972,Strumia:2003zx,Formaggio:2012cpf}. }

  \label{fig:water-sigma}
\end{figure}

Charged-current (CC) threshold for muon-flavor neutrinos on nucleons is about 110~MeV (a few tens of MeV higher for nucleons bound in nuclei) and for tau-flavor neutrinos is 3.5~GeV, so we assume signals are created by electron or muon fluxes.  We assume both single-flavor and mixed-flavor fluxes and compute the number of events in both CC and NC channels in Super-K corresponding to the fluence for the maximum probability of the LZ recoil event.    The cross sections for the relevant interactions of neutrinos and antineutrinos are shown in Fig.~\ref{fig:water-sigma} (we refer to CC quasi-elastic, CC inelastic, and NC inelastic interactions collectively as ``inelastic," in contrast to CEvNS.)   For CC interactions, unlike CEvNS, the observable energy scale is typically of the same order as the neutrino energy, and detection efficiency is high,  although some energy can be lost to unobservable channels (e.g., final-state particles below Cherenkov threshold) depending on the detector type. For NC excitations, however, observables have lower detection efficiency~\cite{Super-Kamiokande:2019hga}.  Simplified cross section modeling and  Super-K detection efficiency assumption details are given in Appendices~\ref{app:qe} and~\ref{app:water}.
 
\begin{figure}[htbp]
  \centering
  \includegraphics[width=\columnwidth]{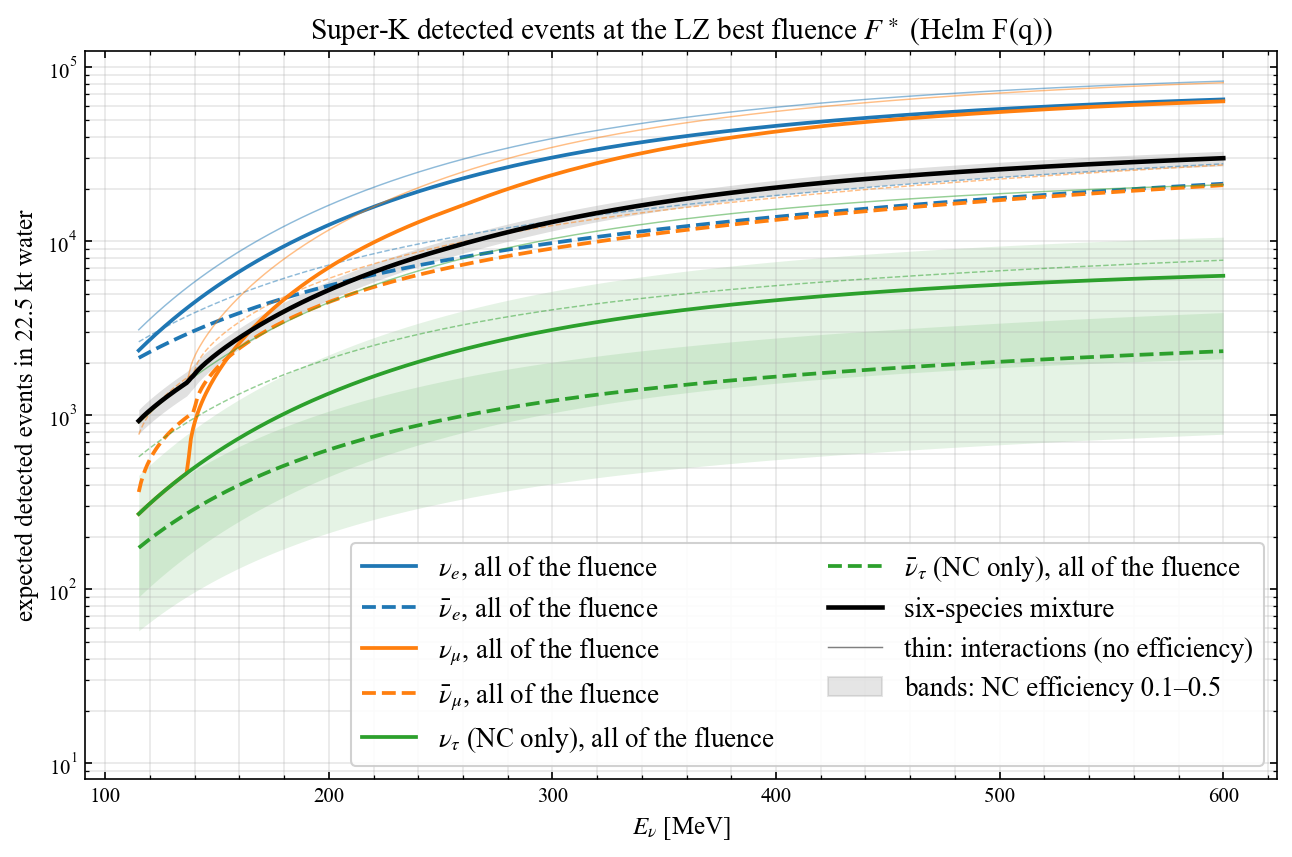}
  \caption{ Expected mean counts in water as a function of energy for different flavors at the maximum-probability fluence $F^*$, assuming fluence is entirely one species, as well as for a mixed-flavor assumption.  A range of efficiencies is assumed for NC detection.}

  \label{fig:water-counts-at-fstar}
\end{figure}

\begin{figure*}[htbp]
  \centering
  \includegraphics[width=\textwidth]{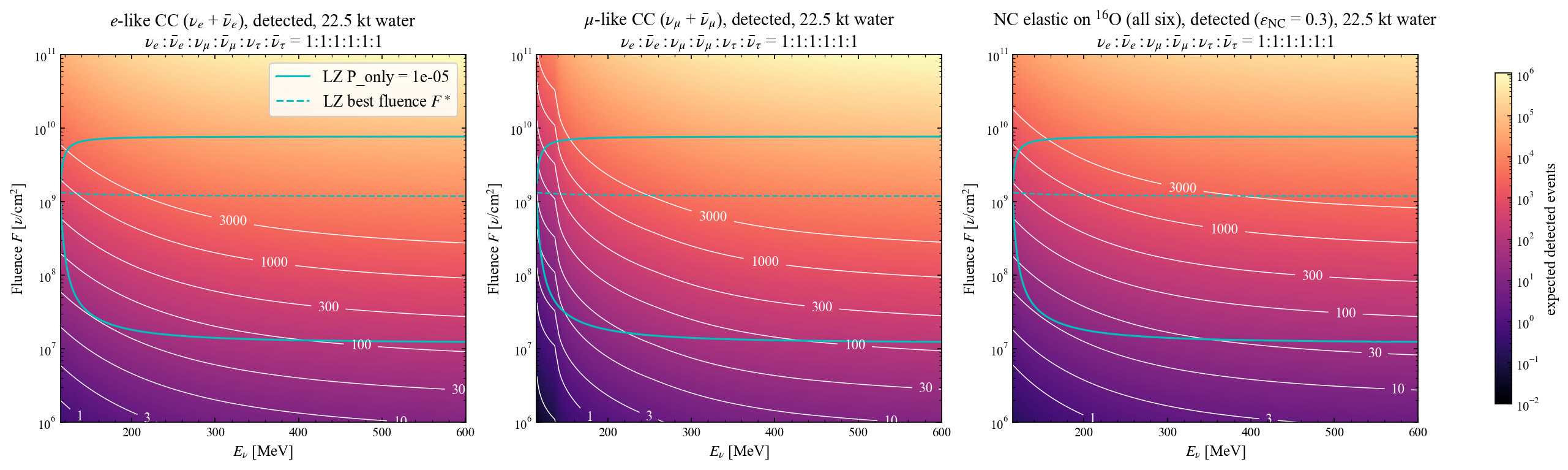}
  \caption{Expected mean counts for different interaction channels under the assumption of fluence equally divided between flavors. The dashed aqua line corresponds to the most probable fluence $F^*$  and the solid aqua line corresponds to a probability of 10$^{-5}$.}

  \label{fig:water-maps-mix6}
\end{figure*}

Since we are assuming nothing about the nature of the source, we ignore neutrino oscillations and choose a range of flavor contents to bracket possibilities.
Assuming only single-flavor fluences, the event counts in water are shown in Fig.~\ref{fig:water-counts-at-fstar}.    Event counts assuming the flavors are equally mixed are shown in Fig.~\ref{fig:water-maps-mix6}.  In all cases, the expected counts in SK  are very large, in the hundreds or more, which would be noticeable for almost any time window over the lifetime of the LZ run.  There are some possible fluences (sometimes requiring $F<F^*$) in the pure-tau or mixed-flavor cases for which total counts in SK would be less than 100; however given that Super-K observes $\sim$ 10 atmospheric neutrinos per day~\cite{Super-Kamiokande:2017yvm}, the transient would have to be spread over weeks in order not to show up as a distinct burst of $\gtrsim$100-MeV-scale events. While $\nu_\tau$ can be generated by oscillations, a pure-$\nu_\tau$ source would require an exotic production mechanism.  The mixed-flavor cases with relatively small numbers of SK events correspond to smaller-than-already-small-maximum probabilities of the LZ event.   The conclusion is that even in the unlikely hard-CEvNS-scatter case for LZ, the corresponding neutrino flux would be easy to see in large detectors outside of rather contrived scenarios.  

% =========================================================================
\subsection{Inelastics in xenon}
\label{sec:xe-inel}

\begin{figure}[htbp]
  \centering
  \includegraphics[width=\columnwidth]{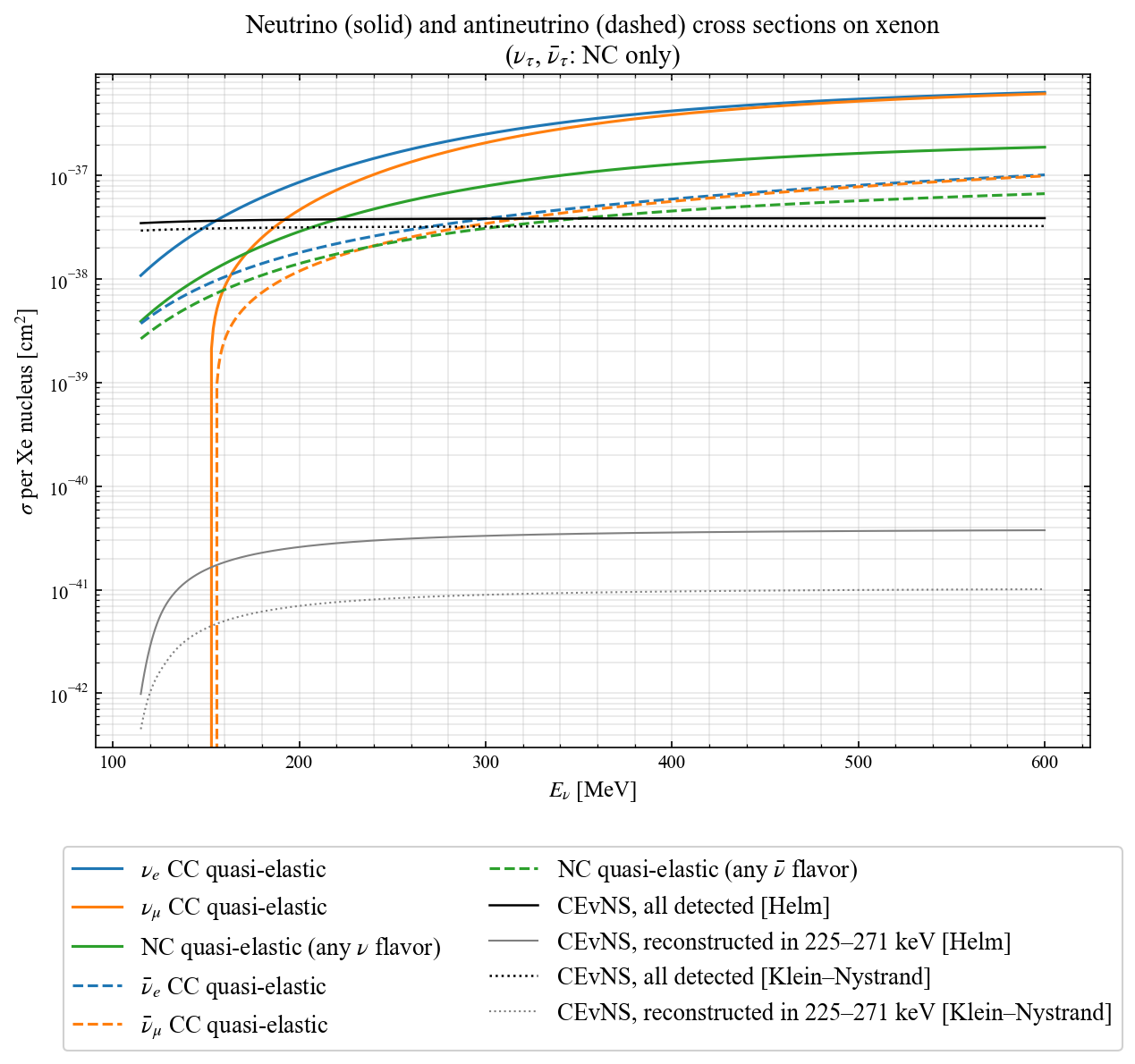}
  \caption{Cross sections per Xe nucleus vs $E_\nu$~\cite{LlewellynSmith:1972,Ahrens:1987,Smith:1972,Moniz:1971mt,Bernard:2002} for relevant interactions in xenon, including both inelastics and CEvNS.}

  \label{fig:xenon-sigma}
\end{figure}

\begin{figure}[htbp]
  \centering
  \includegraphics[width=\columnwidth]{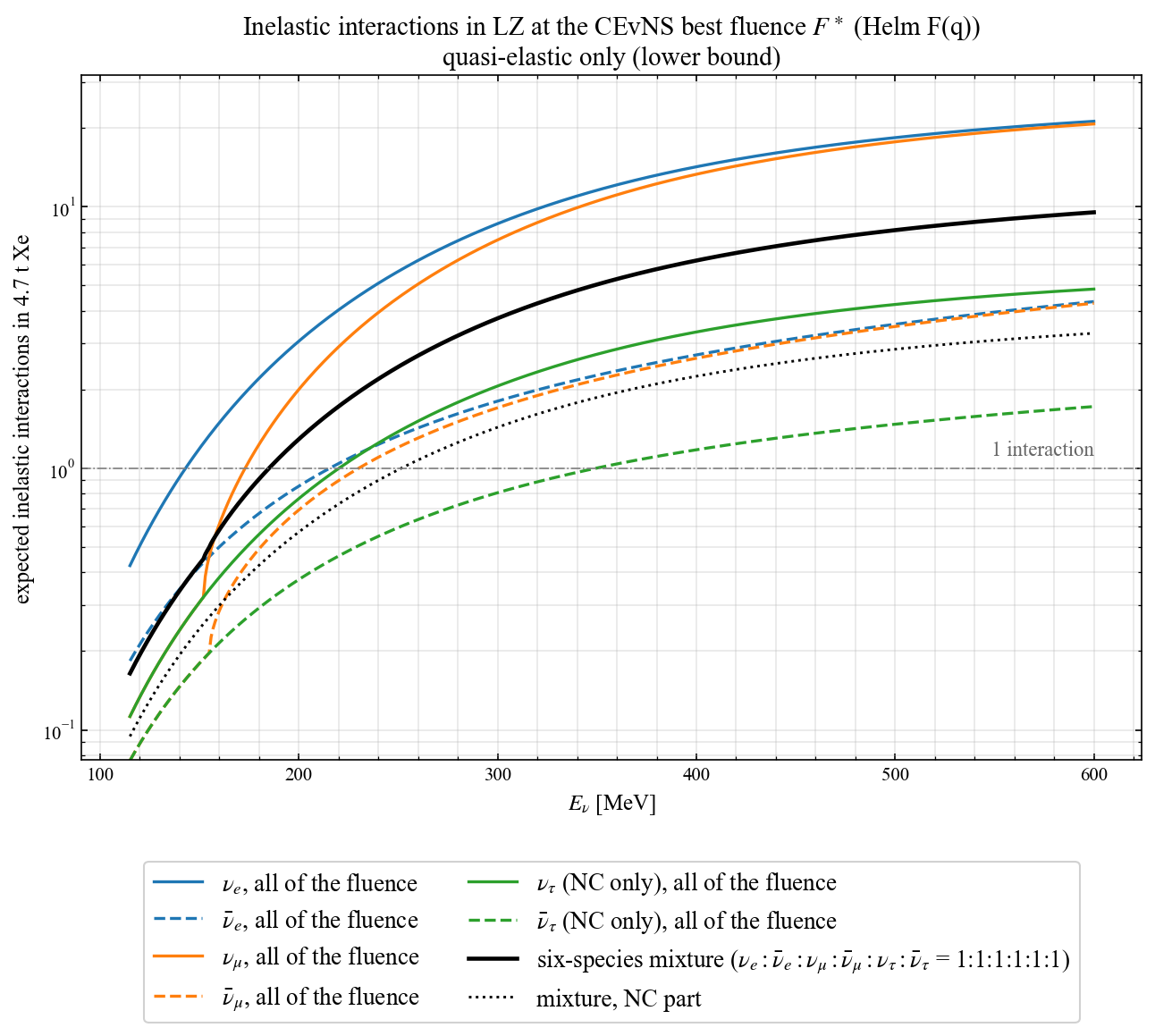}
  \caption{Expected interactions in xenon corresponding to the maximum-probability fluence $F^*$, for different flavor-content assumptions.  Detection efficiencies are not applied here.}

  \label{fig:xenon-inel-fstar}
\end{figure}

We now consider that inelastic interactions for neutrinos in the $>$100 MeV range could occur in LZ itself at appreciable rates, in spite of its small size, given the large size of $F^*$.  Figure~\ref{fig:xenon-sigma} shows relevant cross sections, although these have significant uncertainties.  We perform a corresponding calculation of expected rates for different flavor content assumptions; the results are shown in Fig.~\ref{fig:xenon-inel-fstar}.  These events would show up with MeV-scale electronic-recoil-like energy deposition. Given expected count numbers in the 0.5 to 20 range at $F^*$, the rate might be neither negligible nor overwhelming.  These events,  however, especially CC ones, would likely have sufficient energy deposition to resemble cosmic-ray muon events and could create signals in the LZ skin and veto.
Ref.~\cite{LZ:2026axp} does state that ``no anomalous populations were observed'' in calibration or science data around the event time, but does not specify the detailed nature of the check.
A dedicated coincidence analysis check within LZ (and similar detectors) could potentially be interesting.

% =========================================================================
\section{Power-law spectra}
\label{sec:powerlaw}
% TEXT
As natural neutrino spectra tend to resemble power laws, we next assume power-law spectra, although this does not alleviate the problem of deficit of low-energy recoils in LZ, which holds for any spectral shape.    We assume a  power-law spectrum of the form 
\begin{equation}
  \frac{d\Phi}{d\Enu} = F\left(\frac{\Enu}{\Epiv}\right)^{-\gamma},
  \qquad
  E_\mathrm{lo}\le\Enu\le E_\mathrm{hi},
  \label{eq:powerlaw}
\end{equation}

for which the corresponding event rates can be computed with
\begin{equation}
  \begin{gathered}
  K_X(\gamma) = \int_{E_\mathrm{lo}}^{E_\mathrm{hi}}\left(\frac{\Enu}{\Epiv}\right)^{-\gamma}k_X(\Enu)\,d\Enu,\\
  N_X = F\,K_X(\gamma).
  \end{gathered}
  \label{eq:K}
\end{equation}

Here $\Epiv=1$~MeV, $E_\mathrm{lo}=100$~MeV, and $E_\mathrm{hi}=1000$~MeV. (Note $F$ here is the fluence normalization at $\Epiv$ in cm$^{-2}$MeV$^{-1}$.)  In this case the probability of the single LZ event is,

\begin{equation}
  \begin{gathered}
  \Ponly = F\Kwin\,e^{-F\Ktot},\\
  F^\ast = \frac{1}{\Ktot},
  \qquad
  \Pmax = \frac{\Kwin}{e\,\Ktot}.
  \end{gathered}
  \label{eq:Ponly-pl}
\end{equation}

\begin{figure}[htbp]
  \centering
  \includegraphics[width=\columnwidth]{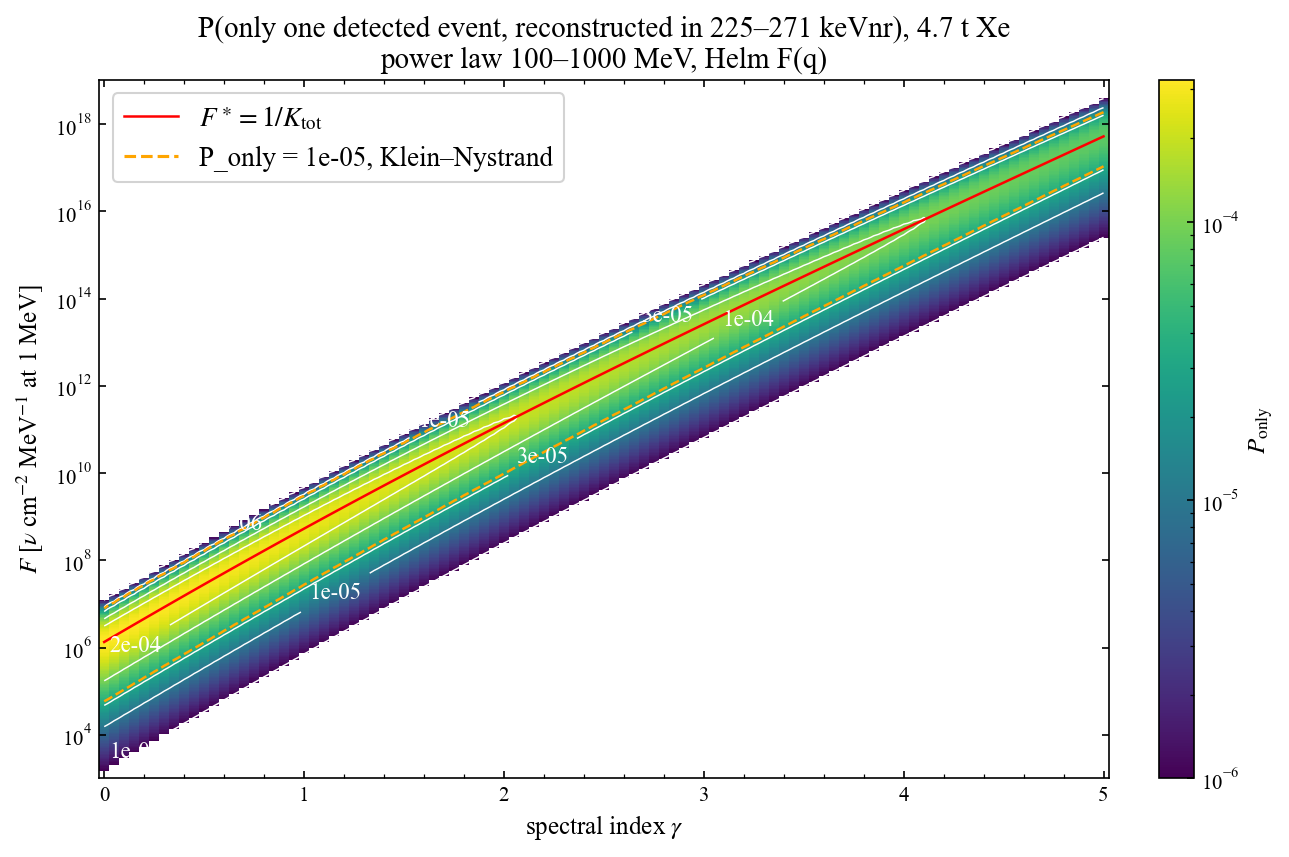}
  \caption{Probability of the LZ event as a function of fluence and spectral index, under the Helm form-factor assumption.  The red line corresponds to $F^*$.  The dashed orange line corresponds to the Klein--Nystrand form factor assumption at $\Ponly = 10^{-5}$. }

  \label{fig:powerlaw-only}
\end{figure}

The probability of the LZ event as a function of power-law index $\gamma$ and $F$ is shown in Fig.~\ref{fig:powerlaw-only}.

\begin{figure}[htbp]
  \centering
  \includegraphics[width=\columnwidth]{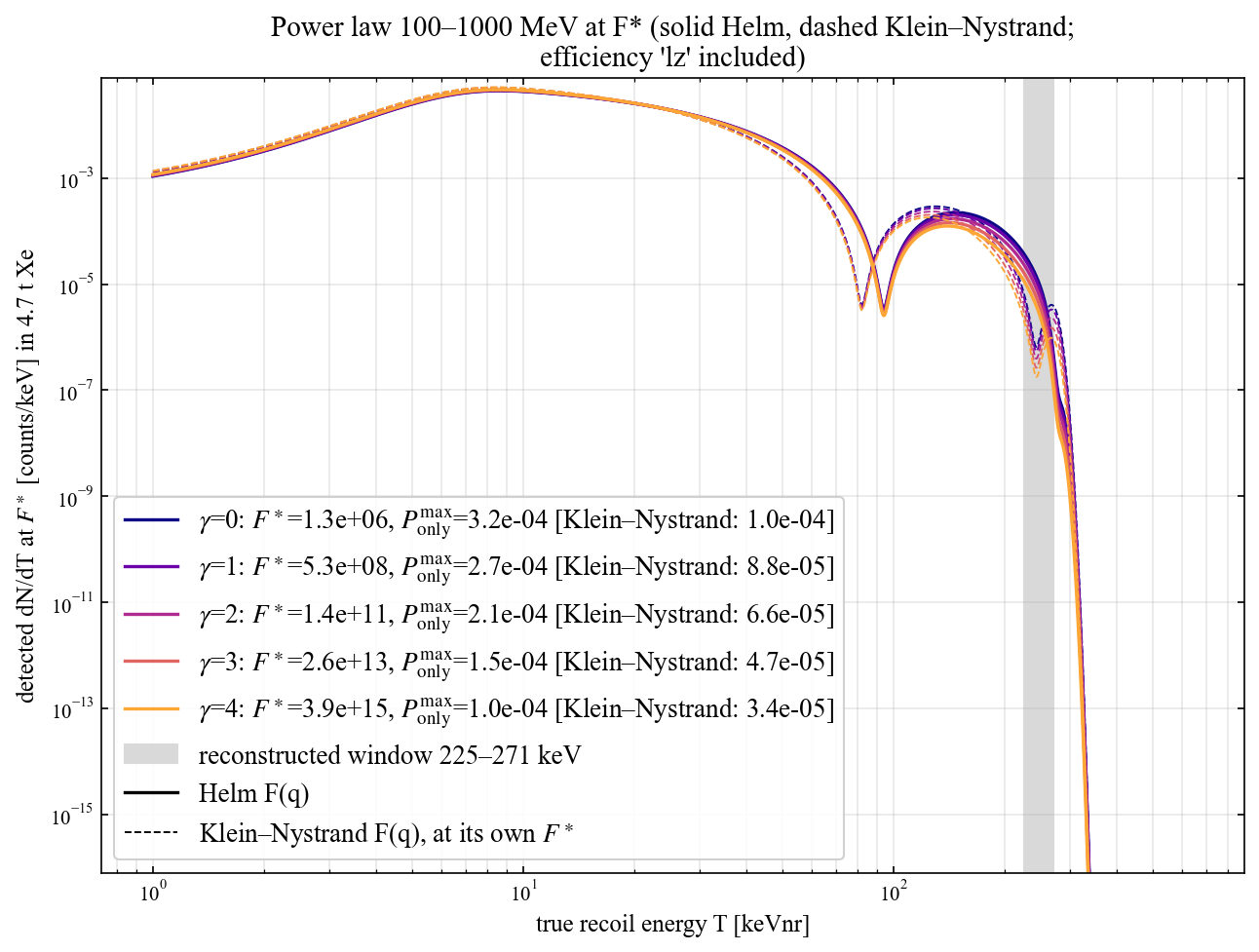}
  \caption{Example expected CEvNS recoil spectra for different power-law fluence and spectral index assumptions.}

  \label{fig:spectra-powerlaw}
\end{figure}

Figure~\ref{fig:spectra-powerlaw} gives some examples of expected recoil spectra for specific power laws, folded with LZ efficiency.

\begin{figure}[htbp]
  \centering
  \includegraphics[width=\columnwidth]{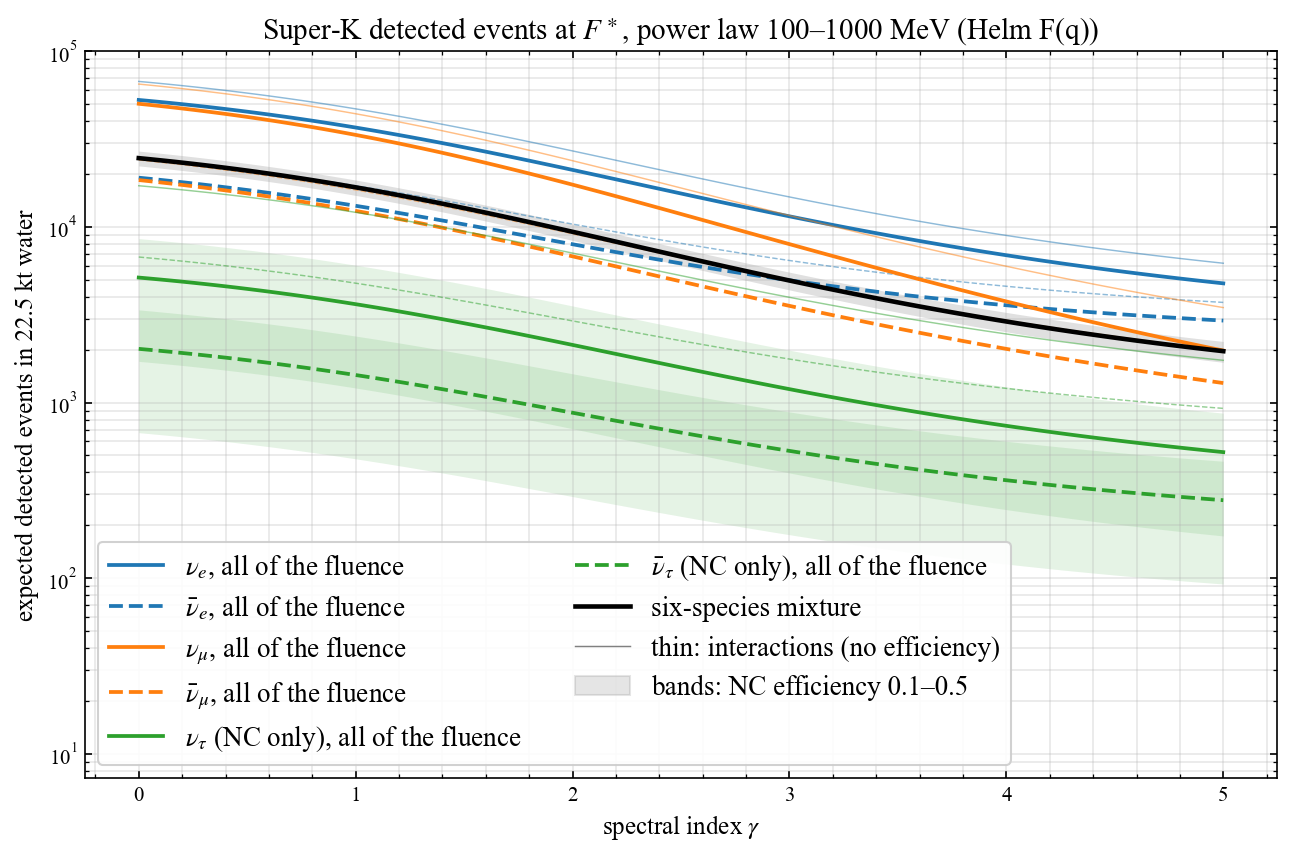}
  \caption{Water-Cherenkov counts for different flavor content assumptions, for $F=F^*$ as a function of $\gamma$, for the power-law case. A range of efficiencies is assumed for NC detection.}

  \label{fig:powerlaw-water}
\end{figure}

\begin{figure}[htbp]
  \centering
  \includegraphics[width=\columnwidth]{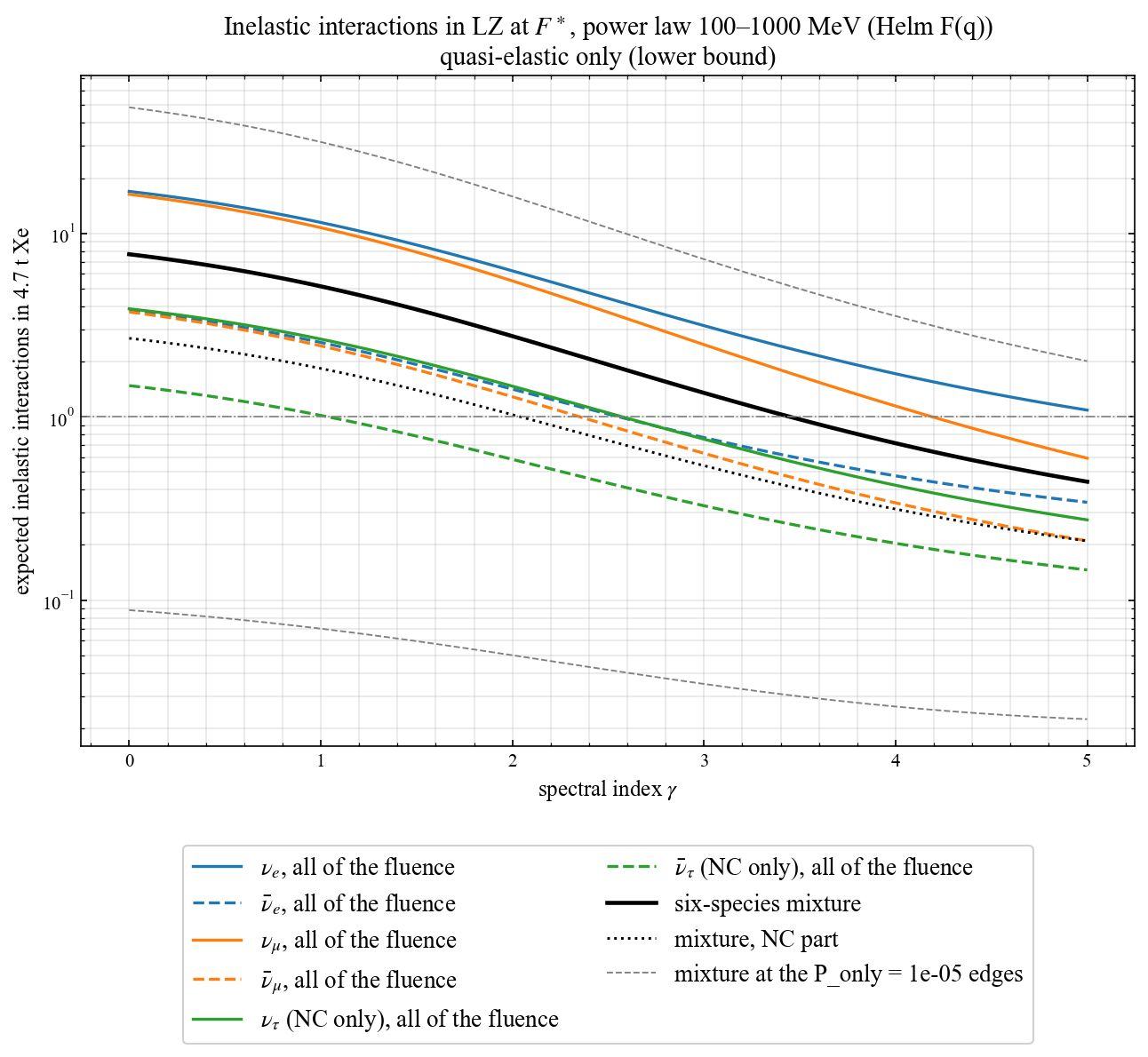}
  \caption{Expected inelastic event counts in 4.7~t of xenon at  $F=F^*$ for the power-law assumption as a function of spectral index $\gamma$, for different flavor content assumptions. }

  \label{fig:powerlaw-xenon-inel}
\end{figure}

The event rates in SK as a function of power-law spectral parameters are shown in Fig.~\ref{fig:powerlaw-water}.  As for the monochromatic case, the event rates are unmissable for any time window.  Unless the time window is narrow and the detector was not functioning during that period, the explanation is surely statistically implausible.  The expected rates in xenon (Fig.~\ref{fig:powerlaw-xenon-inel}) are, however, in a range such that it could be interesting to check for a coincident excess of high-energy events with the 248~keVr event.

% =========================================================================
\subsection{Comparison with the atmospheric neutrino flux}
\label{sec:atm}
% TEXT  \cite{Honda:2011}

\begin{figure}[htbp]
  \centering
  \includegraphics[width=\columnwidth]{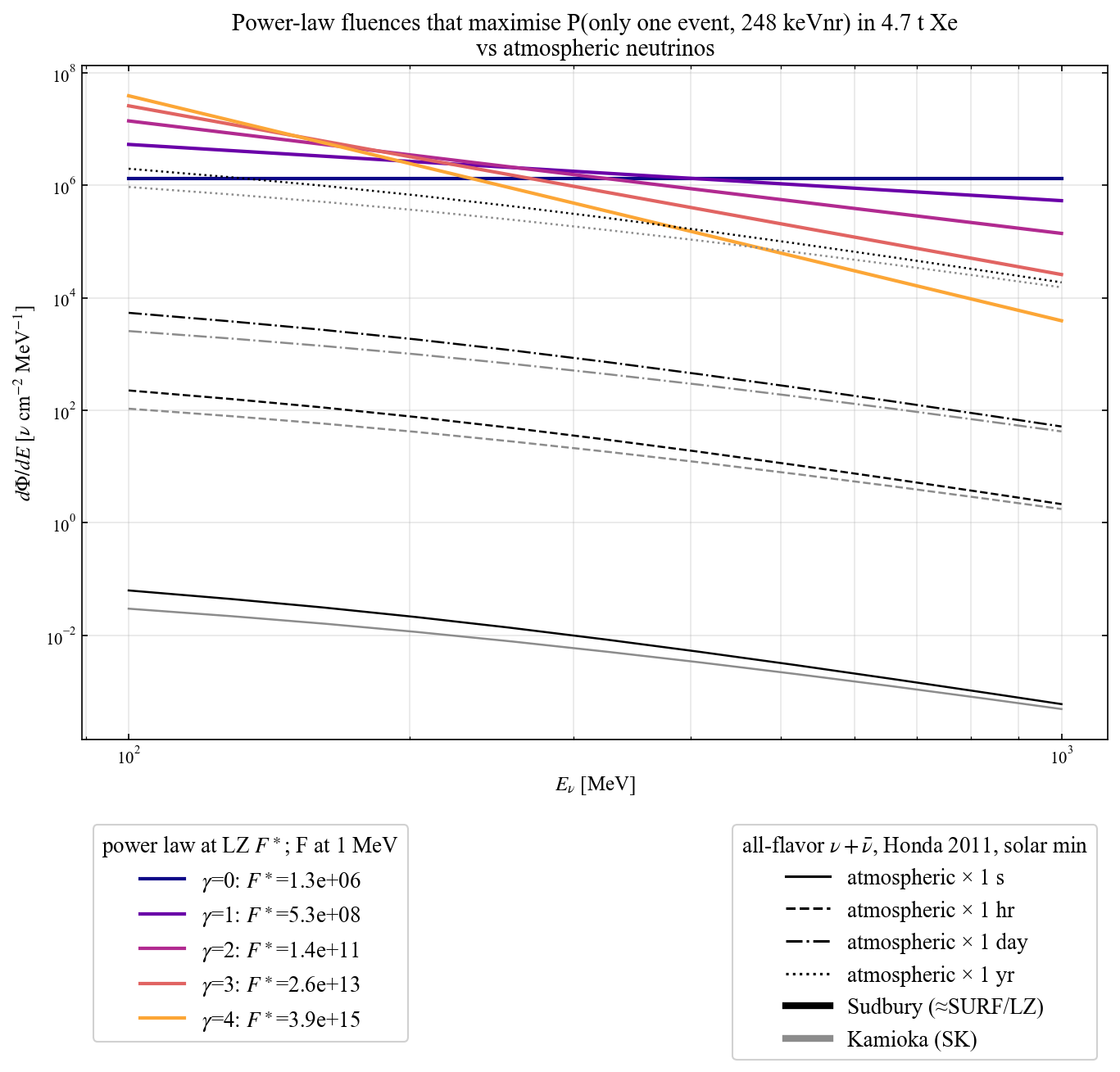}
  \caption{Power law fluences that maximize probability of the LZ recoil for different power-law spectral index assumptions, compared to approximate atmospheric fluxes integrated over different time windows.}

  \label{fig:atm}
\end{figure}

Finally, for completeness, we compare to atmospheric neutrino fluxes, to get a sense of the scale of fluence required.  Figure~\ref{fig:atm} compares approximate atmospheric neutrino fluxes from Honda et al.~\cite{Honda:2011} at two locations, integrated over different time windows, to the maximum-probability fluences for the LZ event.  The highest-probability fluences correspond to typically more than one year's worth of atmospheric neutrinos.

We note that Ref.~\cite{LZ:2026axp} estimates about 0.1~total atmospheric neutrino events over the full live time, which is consistent with our calculation of 0.11~expected events for 2.8~t-yr.

% =========================================================================
\section{Discussion}
\label{sec:discussion}
% TEXT

We find that not only is any kind of neutrino flux creating the LZ event as a CEvNS recoil implausible, given that it would need to be an improbably hard scatter in the tail of a rapidly falling recoil spectrum, but that any such fluence would create an abundance of events in Super-K (and other large detectors) over the relevant time window. Such a burst would be hard to miss over any timescale, unless the large detector were not functioning during the relevant interval.  We do not compute uncertainties on event rates and probabilities in detail, given that the main quantitative results for LZ event probability and corresponding inelastic event rates are robustly non-marginal.  Some uncertain parameters would change event rates by factors of a few.  For example, CEvNS form factor choice results in a factor of about three change in estimated rates.   However, most modeling refinements would change answers less than a factor of two.  Since some inelastic interaction modes, such as pion production, are omitted, the predicted inelastic rates are even conservatively low.  We therefore expect our general conclusions to be insensitive to details of our  modeling of form factors, cross sections, and efficiencies.

This analysis does not, however, rule out the possibility of some transient exotic source for the LZ event.  If one can devise a beyond-the-standard-model (BSM) scenario that would create a recoil or recoil-like event in LZ in a short time window with a negligible or attenuated signal in a large detector like Super-K or JUNO, there could be a signal, perhaps so far unnoticed, during the relevant time interval.  We suggest a transient search for unusual activity in time windows coincident with the LZ event on June 16, 2023 or subsequent candidates~\cite{Super-Kamiokande:2021the,Super-Kamiokande:2016kji,KamLAND-Zen:2024eml,SNO:2021xpa,SNO:2025chx,NOvA:2020dll}.

\section{Conclusion}
\label{sec:conclusion}

The apparent dearth of low-energy recoils that would be expected in coincidence with a hard CEvNS scatter like the observed LZ event quite strongly disfavors its interpretation as originating from a neutrino transient.  Furthermore, the accompanying inelastic events in neutrino detectors, including LZ itself, would very likely be noticeable.  We note that the improbable-hard-scatter argument is time-independent; the coincident inelastic argument depends on the assumption of a transient signal.
Because there are some possible scenarios, even for SM neutrinos, for which a transient signal might be relatively inconspicuous, it would be worth a check in the relevant data period.  We suggest also inter-experiment coincident time-window searches in order to investigate BSM scenarios for which the signal might be transient. 

\section*{Acknowledgements}
The author thanks Dan Akerib, Alex Friedland, Greg Madejski, Tom Shutt, Ann Wang, and Linda Xu for discussions.  The author's research is funded by the US Department of Energy and the National Science Foundation.

\section*{AI Use Disclosure}
Claude (Anthropic), primarily Opus 5.5, was used for assistance in coding, plot generation, fact and error checking, reference searches and synthesis, and feedback.   AI code output was checked by the author.   All text content is the author's own.

\appendix

\section{Details of assumptions}
\label{app:assumptions}

Here we provide more details on some of the assumptions used in the calculation.  Code is available at \url{https://github.com/schol/lzsk/}.

% =========================================================================
\subsection{CEvNS in xenon}
\label{app:cevns}

The Helm and Klein--Nystrand form factors and associated parameters used to calculate CEvNS event rates are:

% ------------------------------------------------ form factors
\begin{equation}
  \begin{gathered}
  \mathcal{F}_\mathrm{Helm}(q) = \frac{3\,j_1(qr_n)}{qr_n}\,e^{-q^2s^2/2},\\
  r_n^2 = c^2+\tfrac{7}{3}\pi^2a_\mathrm{H}^2-5s^2,\qquad c = 1.23A^{1/3}-0.60~\mathrm{fm},\\
  a_\mathrm{H} = 0.52~\mathrm{fm},\qquad s = 0.9~\mathrm{fm},
  \end{gathered}
  \label{eq:app-helm}
\end{equation}

\begin{equation}
  \begin{gathered}
  \mathcal{F}_\mathrm{KN}(q) = \frac{3\,j_1(qR_A)}{qR_A}\,\frac{1}{1+q^2a_k^2},\\
  R_A = 1.23A^{1/3}~\mathrm{fm},\qquad a_k = 0.7~\mathrm{fm},
  \end{gathered}
  \label{eq:app-kn}
\end{equation}

where $j_1$ is the spherical Bessel function and $A$ is the number of nucleons in the nucleus. Parameter values for the CEvNS calculation are given in Table~\ref{tab:app-cevns}.

\begin{table}[htbp]
  \caption{Parameters used for CEvNS event rate calculation.}
  \label{tab:app-cevns}
  \centering
  \begin{ruledtabular}
  \begin{tabular}{lll}
  Quantity & Value & Ref. \\
  \hline
  $G_F$ & $1.1663787\times10^{-5}~\mathrm{GeV}^{-2}$ & \cite{PDG:2024} \\
  $\sin^2\theta_W$ (CEvNS, low $Q^2$) & 0.23857 & \cite{Erler:2018} \\
  Isotopic composition $f_i$ & natural Xe & \cite{Meija:2016} \\
  $m_\mathrm{Xe}$ & 131.293~g/mol & \cite{Meija:2016} \\
  Neutrinos vs.\ antineutrinos & identical & \\
  \end{tabular}
  \end{ruledtabular}
\end{table}

% =========================================================================
\subsection{LZ detector response}
\label{app:lz}

LZ detection response for quantities in Eq.~\eqref{eq:k} is modeled based on Ref.~\cite{LZ:2026axp} and an assumed Gaussian resolution.  We have,

\begin{equation}
  p_\mathrm{win}(T) = \mathcal{N}\!\left(\frac{\Rhi-T}{\sigma_R(T)}\right)-\mathcal{N}\!\left(\frac{\Rlo-T}{\sigma_R(T)}\right),
  \label{eq:app-pwin}
\end{equation}

where $\mathcal{N}$ is the normal cumulative function. 
Resolution and energy window are modeled according to:

% ------------------------------------------------ resolution and window
\begin{equation}
  \begin{gathered}
  \sigma_R(T) = \sqrt{a^2T+(bT)^2},\qquad a = 1.46~\mathrm{keV}^{1/2},\quad b = 0,\\
  \sigma_R(T_0) = 23~\mathrm{keV},\qquad [\Rlo,\Rhi] = [225,\,271]~\mathrm{keV}.
  \end{gathered}
  \label{eq:app-res}
\end{equation}

The detection efficiency is modeled as
% ------------------------------------------------ LZ efficiency
\begin{equation}
  \begin{gathered}
  \epsilon(T) = \epsilon_0\,\mathcal{N}\!\left(\frac{T-T_a}{w_\mathrm{lo}}\right)\mathcal{N}\!\left(\frac{T_b-T}{w_\mathrm{hi}}\right),\\
  \epsilon(5.4~\mathrm{keV}) = \epsilon(269.9~\mathrm{keV}) = \tfrac{1}{2},\\
  \epsilon_0 = 0.96,\qquad w_\mathrm{lo} = 2~\mathrm{keV},\qquad w_\mathrm{hi} = 10~\mathrm{keV},
  \end{gathered}
  \label{eq:app-eff}
\end{equation}

where $T_a$ and $T_b$ are the 50\% points.

% =========================================================================
\subsection{Flavor content}
\label{app:flavor}

% ------------------------------------------------ flavor content

Flavor content of neutrino fluence is described as:

\begin{equation}
  \begin{gathered}
  F_\alpha = \tfrac{1}{6}F,\quad \alpha\in\{\nu_e,\bar\nu_e,\nu_\mu,\bar\nu_\mu,\nu_\tau,\bar\nu_\tau\}\quad(\text{6-species}).
  \end{gathered}
  \label{eq:app-mix}
\end{equation}

% =========================================================================
\subsection{Quasi-elastic cross sections}
\label{app:qe}

The quasi-elastic cross sections used for the inelastic event rate calculations in water for neutrinos on nucleons are calculated using Llewellyn Smith nucleon cross sections with dipole form factors, and Fermi gas with Pauli blocking and binding-energy shift.

The free-nucleon CC quasi-elastic cross section expressions are, with $+$ for $\nu$ and $-$ for $\bar\nu$, with $g_A>0$:

\begin{equation}
  \begin{gathered}
  \frac{d\sigma}{dQ^2} = \frac{M^2G_F^2\cos^2\theta_C}{8\pi\Enu^2}
  \left[A \pm B\,\frac{s-u}{M^2} + C\,\frac{(s-u)^2}{M^4}\right],\\
  s-u = 4M\Enu - Q^2 - m_\ell^2,\qquad \tau = \frac{Q^2}{4M^2},
  \end{gathered}
  \label{eq:app-ls}
\end{equation}

\begin{equation}
  \begin{gathered}
  \begin{split}
  A = \frac{m_\ell^2+Q^2}{M^2}\Big[&(1+\tau)F_A^2-(1-\tau)F_1^2\\
  &+\tau(1-\tau)F_2^2+4\tau F_1F_2\\
  &-\frac{m_\ell^2}{4M^2}\Big((F_1+F_2)^2+(F_A+2F_P)^2\\
  &\qquad\qquad-\Big(\frac{Q^2}{M^2}+4\Big)F_P^2\Big)\Big],
  \end{split}\\
  B = \frac{Q^2}{M^2}\,F_A(F_1+F_2),\\
  C = \tfrac{1}{4}\left(F_A^2+F_1^2+\tau F_2^2\right).
  \end{gathered}
  \label{eq:app-abc}
\end{equation}

Form factors assumed are:
% ---- form factors: dipole vector (CVC) and axial, PCAC pseudoscalar
\begin{equation}
  \begin{gathered}
  G_D(Q^2) = \left(1+\frac{Q^2}{M_V^2}\right)^{-2},\\
  F_A(Q^2) = \frac{g_A}{\left(1+Q^2/M_A^2\right)^{2}},\\
  G_E^V = G_D,\qquad G_M^V = (\mu_p-\mu_n)\,G_D,\\
  F_1 = \frac{G_E^V+\tau G_M^V}{1+\tau},\qquad F_2 = \frac{G_M^V-G_E^V}{1+\tau},\\
  F_P = \frac{2M^2F_A}{m_\pi^2+Q^2}.
  \end{gathered}
  \label{eq:app-qe}
\end{equation}

% ---- NC elastic on nucleon N = p (+) or n (-): same expression with these substitutions

The NC elastic cross sections on protons (upper sign) and neutrons (lower sign) use the same expressions with the following substitutions:

\begin{equation}
  \begin{gathered}
  \cos\theta_C\to1,\qquad m_\ell\to0,\qquad F_P\to0,\\
  F_{1,2}\to\pm\tfrac{1}{2}F_{1,2}^V-2\sin^2\theta_W\,F_{1,2}^{N},\\
  F_A\to\tfrac{1}{2}\left(\pm g_A-\Delta s\right)\left(1+Q^2/M_A^2\right)^{-2},
  \end{gathered}
  \label{eq:app-nce}
\end{equation}

where $F^V_{1,2}$ are the isovector form factors $F_1$ and $F_2$ of Eq.~\eqref{eq:app-qe},
and $F^N_{1,2}$ are the Dirac and Pauli form factors of the struck proton or neutron
(with $G_E^n = 0$).

Cross sections for bound nucleons, taking into account binding-energy shift and Pauli blocking, are:

\begin{equation}
  \begin{gathered}
  \sigma_\mathrm{bound}(\Enu) = \int dQ^2\,\left[\frac{d\sigma}{dQ^2}\right]_\mathrm{free}\!\left(\Enu-E_B,\,Q^2\right)\\
  \times R_\mathrm{Pauli}(x),\\
  R_\mathrm{Pauli}(x) =
  \begin{cases}
  \tfrac{3}{4}x - \tfrac{1}{16}x^3, & x < 2,\\
  1, & x \ge 2,
  \end{cases}\\
  x = \frac{|\vec q\,|}{k_F},\qquad |\vec q\,| = \sqrt{Q^2+\omega^2},\qquad \omega = \frac{Q^2}{2M}.
  \end{gathered}
  \label{eq:app-qe-bound}
\end{equation}

In this context, $M$ is the nucleon mass. $Q^2$ is the squared four-momentum transfer, $\ell$ is the lepton flavor, $m_\ell$ is the charged-lepton mass, $s$ and $u$ are Mandelstam variables,  and $\theta_C$ is the Cabibbo angle.
Values of parameters are given in Table~\ref{tab:app-qe}.

% processes not included (moved from former "Processes not included" subsection)
Not included are resonant pion production~\cite{Rein:1980wg}, two-nucleon (2p2h) and meson-exchange-current contributions~\cite{Nieves:2011pp,Martini:2009uj},  and  Coulomb corrections for charged leptons.

\begin{table}[htbp]
  \caption{Parameters used for inelastic cross sections.}
  \label{tab:app-qe}
  \centering
  \begin{ruledtabular}
  \begin{tabular}{lll}
  Quantity & Value & Ref. \\
  \hline
  $\cos\theta_C$ & 0.97373 & \cite{PDG:2024} \\
  $g_A$ & 1.2754 & \cite{PDG:2024} \\
  $\mu_p$, $\mu_n$ & 2.793, $-1.913$ & \cite{PDG:2024} \\
  $m_\pi$ & 139.57~MeV & \cite{PDG:2024} \\
  $M_V^2$ & $0.71~\mathrm{GeV}^2$ & \cite{LlewellynSmith:1972} \\
  $M_A$ & 1.03~GeV & \cite{Bernard:2002} \\
  $\sin^2\theta_W$ (QE NC) & 0.2312 & \cite{PDG:2024} \\
  $\Delta s$ & 0 & \cite{Ahrens:1987} \\
  $k_F$, $E_B$ ($^{16}$O) & 225~MeV, 27~MeV & \cite{Moniz:1971mt,Smith:1972} \\
  $k_F$, $E_B$ (Xe) & 261~MeV, 42~MeV & \cite{Moniz:1971mt,Smith:1972} \\
%  Free-H IBD check & $<0.3\%$ vs.\ Ref.~\cite{Strumia:2003zx} & \\
  \end{tabular}
  \end{ruledtabular}
\end{table}

% =========================================================================
\subsection{Water targets and Super-K detection efficiency}
\label{app:water}

% ------------------------------------------------ water targets and channels

Water target assumptions are:

\begin{equation}
  \begin{gathered}
  N_{\mathrm{H_2O}} = \frac{M_w N_A}{m_{\mathrm{H_2O}}},\\
  \sigma^\mathrm{CC}_{\nu_\ell} = 8\,\sigma^\mathrm{QE}_{\nu_\ell n}(^{16}\mathrm{O}),\qquad
  \sigma^\mathrm{CC}_{\bar\nu_\ell} = 2\,\sigma^\mathrm{QE}_{\bar\nu_\ell p}(\mathrm{H}) + 8\,\sigma^\mathrm{QE}_{\bar\nu_\ell p}(^{16}\mathrm{O}),\\
  \sigma^\mathrm{NC} = 8\left[\sigma^\mathrm{NC}_{p}(^{16}\mathrm{O})+\sigma^\mathrm{NC}_{n}(^{16}\mathrm{O})\right],
  \end{gathered}
  \label{eq:app-water}
\end{equation}

\begin{equation}
  N^\mathrm{det}_\mathrm{SK} = F\,N_{\mathrm{H_2O}}\sum_{\alpha}\frac{F_\alpha}{F}\sum_{c}\epsilon_c(\Enu)\,\sigma^c_\alpha(\Enu)
  \label{eq:app-sk-det}
\end{equation}

for the sum over channel $c$ and flavor $\alpha$. Super-K detected events at the LZ highest-probability fluence $F^*$ (monochromatic and power law), $ N^{\mathrm{det}\,\ast}_\mathrm{SK}$, are computed as

\begin{equation}
  N^{\mathrm{det}\,\ast}_\mathrm{SK}(\Enu) = \frac{N_{\mathrm{H_2O}}}{\ktot(\Enu)}\sum_{\alpha}\frac{F_\alpha}{F}\sum_{c}\epsilon_c(\Enu)\,\sigma^c_\alpha(\Enu),
  \label{eq:app-sk-det-star}
\end{equation}

\begin{equation}
  \begin{split}
  N^{\mathrm{det}\,\ast}_\mathrm{SK}(\gamma) &= \frac{1}{\Ktot(\gamma)}\int_{E_\mathrm{lo}}^{E_\mathrm{hi}}
    \left(\frac{\Enu}{\Epiv}\right)^{-\gamma}\\
    &\quad\times N_{\mathrm{H_2O}}\sum_{\alpha,c}\frac{F_\alpha}{F}\,\epsilon_c(\Enu)\,\sigma^c_\alpha(\Enu)\,d\Enu.
  \end{split}
  \label{eq:app-sk-det-star-pl}
\end{equation}

\begin{table}[htbp]
  \caption{Parameters used for Super-K event rate calculation.}
  \label{tab:app-sk-eff}
  \centering
  \begin{ruledtabular}
  \begin{tabular}{lcl}
  Channel & $\epsilon_c$ & Ref. \\
  \hline
  $e$-like CC (incl.\ IBD on H) & 0.95 & \cite{Super-Kamiokande:2005mbp} \\
  $\mu$-like CC, $p_\mu > 200$~MeV/$c$ & 0.95 & \cite{Super-Kamiokande:2005mbp} \\
  $\mu$-like CC, $p_\mu < 200$~MeV/$c$ & 0.80 ($\mu^-$) & \cite{Super-Kamiokande:2023ahc} \\
  \quad (decay $e$ only) & 0.96 ($\mu^+$) & \\
  NC elastic on $^{16}$O & 0.3 (0.1--0.5) & \cite{Super-Kamiokande:2019hga} \\
  NC elastic on free H & excluded & \\
  Fiducial mass $M_w$ & 22.5~kt & \cite{SK:2003} \\
  \end{tabular}
  \end{ruledtabular}
\end{table}

Super-K efficiency assumptions are summarized in Table~\ref{tab:app-sk-eff}.  The NC efficiency range reflects that not all NC events create $\gamma$-rays above threshold in Super-K.
SK-Gd neutron tagging~\cite{Super-Kamiokande:2021the} is not included.

% =========================================================================
\subsection{Inelastic interactions in xenon}
\label{app:xe-inel}

Xenon inelastics are computed similarly to Appendix~\ref{app:qe}.

\begin{equation}
  \begin{gathered}
  \sigma^\mathrm{CC}_{\nu_\ell\mathrm{Xe}} = \bar N\,\sigma^\mathrm{QE}_{\nu_\ell n},\qquad
  \sigma^\mathrm{CC}_{\bar\nu_\ell\mathrm{Xe}} = Z\,\sigma^\mathrm{QE}_{\bar\nu_\ell p},\\
  \sigma^\mathrm{NC}_{\mathrm{Xe}} = Z\,\sigma^\mathrm{NC}_{p}+\bar N\,\sigma^\mathrm{NC}_{n},\\
  \bar N = \textstyle\sum_i f_i N_i = 77.3,\qquad Z=54,
  \end{gathered}
  \label{eq:app-xe-sigma}
\end{equation}

\begin{equation}
  \begin{gathered}
  N_\mathrm{inel}^\ast(\Enu) = \frac{n_\mathrm{Xe}}{\ktot(\Enu)}\sum_\alpha\frac{F_\alpha}{F}\sum_c\sigma^c_{\alpha,\mathrm{Xe}}(\Enu),\\
  n_\mathrm{Xe}=\sum_i n_i,
  \end{gathered}
  \label{eq:app-xe-ninel}
\end{equation}

\begin{equation}
  \begin{split}
  N_\mathrm{inel}^\ast(\gamma) &= \frac{1}{\Ktot(\gamma)}\int_{E_\mathrm{lo}}^{E_\mathrm{hi}}
    \left(\frac{\Enu}{\Epiv}\right)^{-\gamma}\\
    &\quad\times n_\mathrm{Xe}\sum_{\alpha,c}\frac{F_\alpha}{F}\,\sigma^c_{\alpha,\mathrm{Xe}}(\Enu)\,d\Enu.
  \end{split}
  \label{eq:app-xe-ninel-pl}
\end{equation}

Discrete nuclear excitations and giant resonances in Xe~\cite{Pirinen:2018gsd} are not included.

% =========================================================================
\subsection{Atmospheric neutrino flux}
\label{app:atm}

The atmospheric event rates are calculated using,

\begin{equation}
  \frac{d\Phi_\mathrm{atm}}{d\Enu} = 4\pi\sum_{\alpha}\left\langle\frac{d^2\Phi_\alpha}{d\Enu\,d\Omega}\right\rangle_{\Omega},
  \qquad \alpha\in\{\nu_e,\bar\nu_e,\nu_\mu,\bar\nu_\mu\},
  \label{eq:app-atm-flux}
\end{equation}

\begin{equation}
  N_X^\mathrm{atm} = T_\mathrm{live}\int\frac{d\Phi_\mathrm{atm}}{d\Enu}\,k_X(\Enu)\,d\Enu,
  \qquad X\in\{\mathrm{win},\mathrm{tot}\},
  \label{eq:app-atm-lz}
\end{equation}

where $T_\mathrm{live}$ is the live time.

\begin{table}[htbp]
  \caption{Parameters used for atmospheric neutrino event rate estimate.}
  \label{tab:app-atm}
  \centering
  \begin{ruledtabular}
  \begin{tabular}{ll}
  Item & Assumption \\
  \hline
  Flux model & HKKM 2011~\cite{Honda:2011} \\
  Solar activity & solar minimum \\
  Angular treatment & zenith/azimuth averaged \\
  & full sky ($4\pi$) \\
  Species & $\nu_e$, $\bar\nu_e$, $\nu_\mu$, $\bar\nu_\mu$ \\
  Oscillations & none \\
  Sites & Kamioka (SK) \\
  & Sudbury (for SURF/LZ) \\
  \end{tabular}
  \end{ruledtabular}
\end{table}

Atmospheric neutrino assumptions are summarized in Table~\ref{tab:app-atm}. Oscillations are not included for simplicity.

% =========================================================================
%\nocite{*}
\bibliography{lzsk}

\end{document}